# A Dark Optical Frequency Ruler Based on Coherence de Broglie Waves

Byoung S. Ham[*]

Department of Electrical Engineering and Computer Science, Gwangju Institute of Science and Technology, 123 Chumdangwagi-ro, Buk-gu, Gwangju 61005, South Korea
(December 28, 2026; [*]bham@gist.ac.kr)

## Abstract

Coherence de Broglie waves (CBWs) enable phase superresolution through cascaded interferometric transformations without requiring multiphoton entanglement. Although this mechanism has been demonstrated experimentally, extending interferometer cascades to higher orders requires increasingly complex optical architectures. Here, we introduce a passive CBW resonator that folds successive path-basis transformations into a recirculating optical cavity, realizing a dark optical frequency ruler. Using a two-mode transfer-matrix framework, we analytically demonstrate that the coherent superposition of successive even-order CBWs produces periodic dark resonances under a prescribed eigenphase-matching condition. Compared with a conventional symmetric Fabry-Perot etalon at identical mirror reflection coefficients and frequency-to-phase conversion rates, the CBW resonator exhibits a twofold increase in spectral-marker density and a fourfold reduction in linewidth in the high-reflectivity limit. Under equal absolute intensity modulation depths and negligible detection background, the corresponding Fisher information is enhanced sixteenfold without modifying the standard shot-noise scaling. Direct numerical calculations of CBW summations corroborate the analytical solutions. These results establish a theoretical framework for a CBW resonator with potential applications in broadband precision spectroscopy, astronomical frequency calibration, and single-photon spectral metrology.

## Introduction

Optical precision in sensing and metrology underpins modern physical measurements, from ultra-precision spectroscopy [1] to astronomical radial velocity measurements [2]. Traditionally, the fundamental limit of measurement sensitivity in classical sensors is governed by the standard quantum limit (SQL), which scales as $1/\sqrt{N_{ph}}$, where $N_{ph}$ represents the number of photons or measurement events used for estimation [3]. To surpass this boundary and reach the Heisenberg limit, quantum metrology exploits highly correlated, nonclassical states, such as multi-photon entangled N00N states [4] or Greenberger-Horne-Zeilinger (GHZ) states [5]. By binding $N$ photons into a collective quantum superposition, the photonic de Broglie wave (PBW) is compressed to $\lambda_N = \lambda_0/N$, allowing superresolution [6,7], whose sensitivity scale can reach the ultimate Heisenberg limit ($1/N$) [3,8]. Despite its profound theoretical elegance, quantum sensing and metrology remain severely challenged in practice because of the extremely low orders of multiphoton generation, vulnerability to photon loss, fringe degradation, and experimental complexity [9-11]. To date, the highest photon number achieved in optical N00N states is five [10], whereas PBW has demonstrated up to 18-qubit GHZ entanglement using three degrees of freedom of six photons [11]. Alternative routes to phase superresolution and enhanced phase sensitivity without multiphoton entanglement have also been demonstrated using multipass single-photon interferometry [12] and coherent optical techniques [13]. Nevertheless, scaling such systems to high orders remains challenging because of accumulated optical losses, phase fluctuations, experimental resource requirements, and scalability. Consequently, engineering a robust platform for achieving quantum-like phase superresolution using conventional optical sources remains an important objective in optical physics.

To address this challenge, Ham proposed the concept of the coherence de Broglie wave (CBW) as a coherence-based wave analog to PBW [14,15]. Rather than relying on fragile multi-particle quantum correlations, the CBW paradigm utilizes a spatial cascade of phase-correlated linear interferometers, typically implemented as an alternating series of Mach-Zehnder interferometers (MZIs) using a single photon [16]. By strategically realigning the optical path bases between consecutive stages through phase-controlled dummy interferometers, the CBW system enables deterministic accumulation of local phase contributions across the linear chain [14-16]. This interferometric manipulation induces an effective phase-fringe period compression to $\lambda_{CBW} = \lambda_0/N$ for an $N$-stage spatial cascade, mimicking PBW even with order-independent near-unity fringe visibility [16]. Because the underlying physical mechanism relies on first-order intensity correlation of coherence optics, CBW superresolution does not require entangled photons and can be implemented using standard continuous-wave (CW) laser sources [14,16]. The theoretical prediction of CBW phase superresolution [14-16] has recently been experimentally confirmed up to the third order in a spatial open-loop configuration, with near-unity fringe visibility in both single-photon and CW regimes [17]. However, extending CBWs to higher orders introduces a significant architectural challenge: an open-loop spatial cascade requires a progressively longer and more complex chain of optical components. Such spatial scaling imposes increasingly stringent requirements on interferometric alignment and phase stabilization.

In this paper, we propose a solution to overcome the spatial scalability barrier by introducing a passive CBW resonator architecture specifically designed as a high-resolution dark optical frequency ruler (DOFR). By folding the alternating phase geometry of multistage interferometric systems into a recirculating optical cavity, successive cavity round trips effectively emulate an infinite spatial cascade within a single device footprint. Our model accounts for the realistic constraints of a passive resonator, in which circulating intracavity field amplitudes inevitably experience geometric attenuation through successive reflections from the output coupler. Despite this attenuation, the coherent superposition of successive even-order CBW field contributions generates sharp, periodic spectral resonances with ideal extinction. Under identical mirror reflectivity and frequency-to-phase conversion conditions, the CBW resonator exhibits a twofold increase in spectral marker density and a fourfold enhancement in spectral resolution compared with a conventional Fabry-Perot (FP) etalon. Although the CBW resonator retains the classical shot-noise scaling, its limiting Fisher information (FI) is therefore theoretically enhanced by approximately sixteenfold relative to that of the conventional FP etalon under identical incident photon numbers and absolute intensity modulation depth in the ideal background-free limit. The corresponding four-fold reduction in the Cramér-Rao lower bound (CRLB) on frequency estimation standard deviation offers a potential route toward high-resolution optical frequency calibration at moderate mirror reflectivities.

Optical frequency combs have become essential tools for precision frequency calibration and spectroscopy [1,18], with applications ranging from Raman spectroscopy [19] to astronomical radial velocity measurements [2,20,21]. Recent advances in broadband FP etalon calibration have further demonstrated the potential of passive optical resonators for centimeter-per-second radial velocity precision [22]. Unlike conventional bright frequency combs [1,18], DOFRs imprint periodic spectral markers directly onto an incident broadband spectrum, while preserving the surrounding spectral continuum. The utility of dark spectral lines as stable wavelength references has long been established in high-precision stellar radial velocity measurement [23,24], where the linewidth, contrast, and density of spectral markers are critical to measurement precision. The present CBW resonator offers an alternative interferometric architecture with enhanced spectral resolution and marker density under the aforementioned comparison conditions. Furthermore, because CBW superresolution originates from first-order optical coherence rather than higher-order intensity correlations among multiphoton entanglement [14-17], its spectral marking functionality extends naturally to the single-photon regime [12,16]. High-resolution spectral characterization of single photons is particularly important for quantum communications [25,26], frequency-bin-encoded quantum information processing [27], and efficient interfacing between single-photon sources and quantum memories [28]. The proposed CBW DOFR thus offers potential applications ranging from photon-starved astronomical spectroscopy to single-photon spectral metrology. Here, we analytically derive the spectral transfer functions of the CBW resonator using a fixed-order two-mode transfer-matrix formalism and verify the analytical predictions through numerical calculations of the coherent superposition of successive even orders of CBWs.

## Results

### *Theoretical model: Two-mode transfer-matrix framework*

Figure 1a shows an unfolded two-path implementation of CBW interferometry, in which each elementary unit consists of a 50/50 nonpolarizing beam splitter (BS), a phase-bearing section ($\varphi$), a dummy MZI ($D$), and a second BS. The dummy MZI, operating at zero relative phase ($\psi = 0$), exchanges the upper and lower physical paths [14-16]. This path-basis realignment, together with the alternating phase-bearing arms, ensures coherent phase accumulation along each logical path throughout the cascaded structure (see Fig. 1b). In the folded configuration, reciprocal Sagnac interferometers implement the dummy-MZI transformation at both ends of an active MZI (see Fig. 1c). A complete circulation comprises two elementary CBW units, restoring the initial physical path basis while accumulating the corresponding eigenmode-dependent phases. A partially reflecting output coupler enables the coherent superposition of successive even-order CBW fields at a common extraction plane.

In a single-photon analysis, we define the ordered physical path basis $|u\rangle = (1,0)^T$ and $|l\rangle = (0,1)^T$. The two-mode SU(2) transformations underlying CBW interferometry are generated by the Pauli matrices $\sigma_x =$

$\begin{bmatrix} 0 & 1 \\ 1 & 0 \end{bmatrix}$, $\sigma_y = \begin{bmatrix} 0 & -i \\ i & 0 \end{bmatrix}$, and $\sigma_z = \begin{bmatrix} 1 & 0 \\ 0 & -1 \end{bmatrix}$. For the symmetric and lossless BS, the corresponding zero-relative-phase dummy MZI implements $D = (BS)(I)(BS) = i\sigma_x$ up to fixed propagation phases, where $I$ is the identity and $BS = \frac{1}{\sqrt{2}} \begin{bmatrix} 1 & i \\ i & 1 \end{bmatrix} = e^{i\pi\sigma_x/4}$. The elementary lossless transformations preserve the single-photon norm. For example, the first *BS* generates a coherent superposition of two optical paths: $BS|u\rangle = \frac{|u\rangle + i|l\rangle}{\sqrt{2}}$, $BS|l\rangle = \frac{i|u\rangle + |l\rangle}{\sqrt{2}}$. The lossless path transformations are SU(2) operators multiplied by common optical phase factors. Although the common phase does not affect the intensity of a single CBW order, it determines the relative phase between circulation histories in the resonator. Let $\varphi$ be half the differential phase of one phase-bearing section and $\chi$ its common phase. The alternating phase-bearing operators are:

$$P_u = e^{i\chi} \begin{bmatrix} e^{i\varphi} & 0 \\ 0 & e^{-i\varphi} \end{bmatrix} = e^{i\chi} e^{i\varphi\sigma_z}, \tag{1a}$$

$$P_l = e^{i\chi} \begin{bmatrix} e^{-i\varphi} & 0 \\ 0 & e^{i\varphi} \end{bmatrix} = e^{i\chi} e^{-i\varphi\sigma_z}, \tag{1b}$$

where the subscripts *u* and *l* indicate the upper and lower paths, respectively.

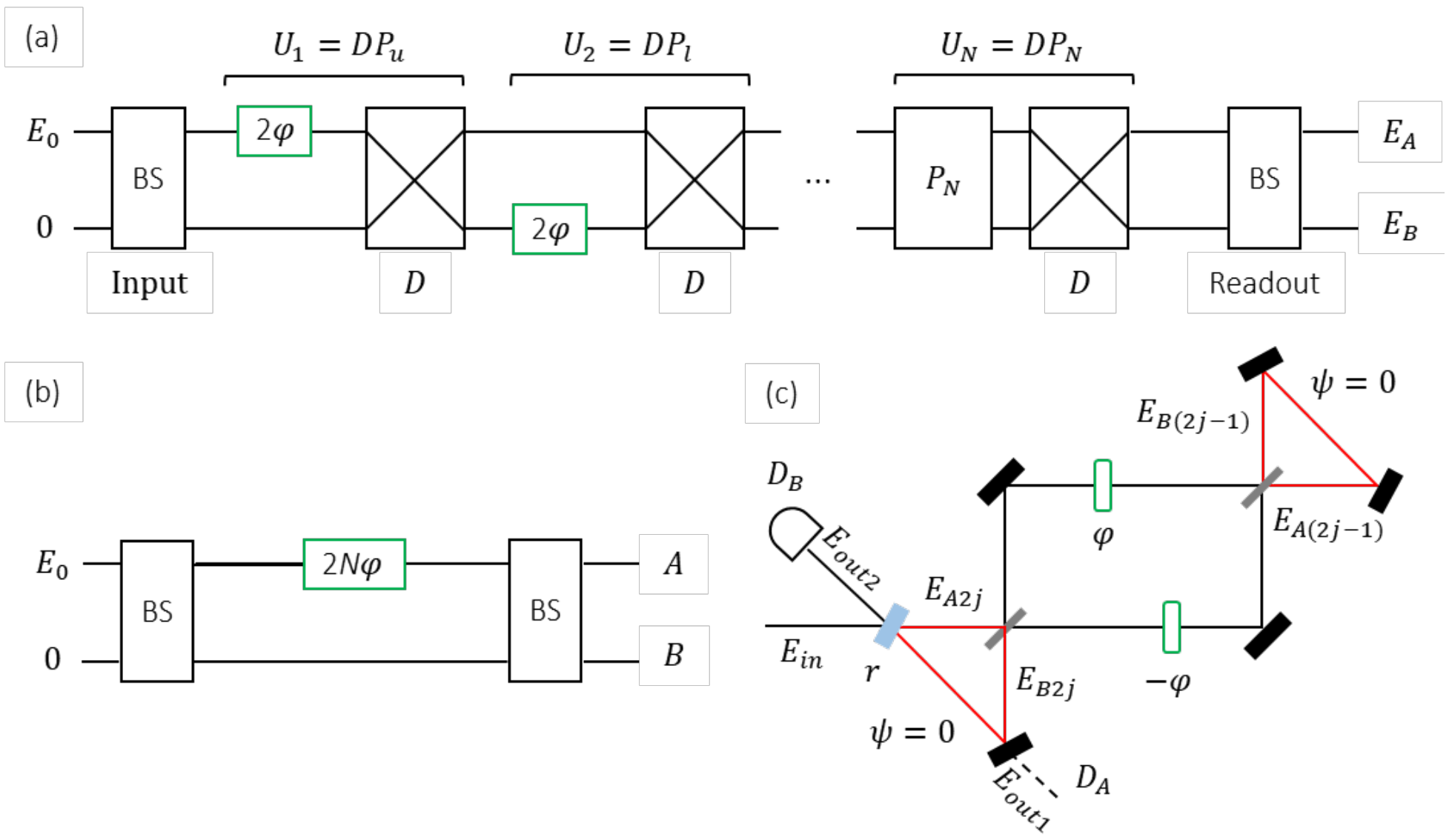

**Fig. 1.** Schematic of CBW generation and the passive CBW resonator. (a) Unfolded two-path cascade using alternating physical unit blocks $U_k = DP_k$, where $P_k = P_u$ for odd *k* and $P_k = P_l$ for even *k*. (b) Equivalent logical MZI with accumulated differential phase $2N\varphi$; the residual path exchange for odd N is removed by logical relabeling. (c) Folded passive CBW resonator, where two Sagnac interferometers implement the dummy-stage condition. BS: balanced nonpolarizing beam splitter; *D*: dummy MZI ($\psi = 0$); *r*: reflection coefficient of the output coupler; $D_B$: detector of $E_{out2}$; $E_{out1}$: blocked output. The physical arm phase $\pm\varphi$ in (c) corresponds to a differential phase of $2\varphi$. All reference planes are defined in the text.

The corresponding unit CBW operators for odd and even stages are expressed by:

$$U_u = DP_u = ie^{i\chi} \begin{bmatrix} 0 & e^{-i\varphi} \\ e^{i\varphi} & 0 \end{bmatrix} = ie^{i\chi} \left( cos\varphi\sigma_x + sin\varphi\sigma_y \right), \tag{2a}$$

$$U_l = DP_l = ie^{i\chi} \begin{bmatrix} 0 & e^{i\varphi} \\ e^{-i\varphi} & 0 \end{bmatrix} = ie^{i\chi} \left( cos\varphi\sigma_x - sin\varphi\sigma_y \right). \tag{2b}$$

All of these operators are unitary: $(BS)^\dagger(BS) = {P_j}^\dagger P_j = D^\dagger D = {U_j}^\dagger U_j = I$. Apart from the common optical phase, the phase operators $P_u$ and $P_l$ represent opposite rotations of the Bloch vector about the z-axis by $-2\varphi$ and $2\varphi$, respectively (see the Supplementary Materials). In contrast, the dummy MZI ($D = i\sigma_x$) performs a $\pi$ rotation about the x-axis, exchanging the two physical paths and reversing the azimuthal angle of an equatorial Bloch vector. Consequently, the composite operators $U_u$ and $U_l$ represent $\pi$ rotations about equatorial axes with opposite azimuthal angles $\pm\varphi$. Defining the path-exchange operator $\mathrm{X} = \sigma_x$, the identity $\mathrm{X}\sigma_z\mathrm{X} = -\sigma_z$ implies $\mathrm{X}P_l\mathrm{X} = P_u$. Repeating the same physical operator cancels the differential phase, $U_u^2 = U_l^2 = -e^{2i\chi}I$, whereas alternating the operators enables coherent phase accumulation in the realigned logical basis. For the *k*th stage, $P_k = X^{k-1}P_uX^{k-1}$ and $U_k = iX^kP_uX^{k-1}$. The intermediate path permutations cancel, yielding $U_n \cdots U_2U_1 = i^NX^NP_u^N = i^NX^Ne^{iN\chi}e^{iN\varphi\sigma_z}$. For odd *N*, the physical path labels are exchanged; for even *N*, they are restored. The differential phase in the logical basis is therefore $2N\varphi$ (see Fig. 1b).

In the folded configuration, thus, the lossless double-block circulation is:

$$U_{RT}(\varphi) = U_lU_u = DP_lDP_u = -P_u^2 = -e^{i2\chi}\begin{bmatrix} e^{i2\varphi} & 0 \\ 0 & e^{-i2\varphi} \end{bmatrix}. \tag{3}$$

Apart from the common optical phases, the diagonal elements of Eq. (3) acquire opposite phases of $\pm 2\varphi$, resulting in a differential phase of $4\varphi$. On the Bloch sphere, the corresponding Bloch vector rotates by $-4\varphi$ about the z-axis (see the Supplementary Materials). The phase-accumulation mechanism in Eq. (3) is analogous to that of the polarization-based multipass interferometer reported by Higgins et al. [12]. In both configurations, basis realignment plays an essential role in ensuring consistent phase accumulation through successive optical transformations. Whereas ref. [12] employs mirror-mediated polarization-basis realignment, the CBW configuration utilizes dummy MZIs for the spatial-path basis realignment [16].

### ***Coherent feedback and the circulation eigenmodes***

The output coupler in Fig. 1c attenuates the circulating field at each reflection. Let $r$ and $t$ be real amplitude reflection and transmission coefficients of an ideal output coupler, with $0 < \mathrm{r} < 1$ and $r^2 + t^2 = 1$. One partial reflection occurs per complete circulation of a round trip. All reflectors (mirrors) are taken to be lossless. Incorporating the fixed dummy-stage phase and all additional propagation and reflection phases into $\Delta$, define $\Theta = \Delta + 2\chi$. The attenuated circulation operator for the second-order CBW is expressed as $K \equiv K_2 = re^{i\Theta}e^{2i\varphi\sigma_z} = \begin{bmatrix} z_+ & 0 \\ 0 & z_- \end{bmatrix}$, where $z_\pm = re^{i(\Theta \pm 2\varphi)}$. Because two successive dummy transformations restore the original physical path basis, the complete circulation operator is diagonal in the orthogonal path basis. The two physical path states thus constitute the circulation eigenmodes of the CBW resonator, independently accumulating their respective optical phases. Including the circulation-dependent attenuation, the corresponding operator for $j$ successive circulations, representing the 2*j*th-order CBW, is given by:

$$K^j \equiv K_{2j} = r^je^{ij\Theta}e^{2ij\varphi\sigma_z}, \tag{4}$$

where ${K_{2j}}^\dagger K_{2j} = r^{2j}I$. The complex quantities $z_\pm$ are the eigenvalues of $K$ ($j$=1), satisfying $K|u\rangle = z_+|u\rangle$ and $K|l\rangle = z_-|l\rangle$. Both eigenmodes experience identical amplitude attenuation $r$, while acquiring distinct eigenphases $\Theta + 2\varphi$ and $\Theta - 2\varphi$. After $j$ complete circulations, their relative eigenphase increases to $4j\varphi$, providing the basis for CBW phase multiplication. The subsequent coherent projection of these eigenmodes onto the common extraction basis leads to the observed CBW interference [17]. The squared norm of a circulating single-photon amplitude is reduced by $r^{2j}$ after $j$ circulations (CBW order $N = 2j$), conditional on initial intracavity injection. The normalized surviving state retains its lossless phase dependence. The optical order counts phase transformations, not input photons.

For an upper-port input, let $E_0$ be the effective input field amplitude for the coherent sum and $\boldsymbol{e}_u = (1,0)^T$. The two-path field after the input *BS* is $\boldsymbol{E}_0 = E_0BS\boldsymbol{e}_u = E_0(1,0)^T/\sqrt{2}$. The circulating field after $j$ complete circulations is $\mathbf{E}_{int}^{(2j)} = K^j\mathbf{E}_0 = \frac{E_0r^je^{ij\Theta}}{\sqrt{2}}\begin{bmatrix} e^{2ij\Theta} \\ ie^{-2ij\Theta} \end{bmatrix}$. Choosing the balanced readout operator $W = BS^\dagger$ and fixing the output port labels as A and B, we obtain, using the identity $BS^\dagger\sigma_zBS = -\sigma_y$, $BS^\dagger K^jBS = r^je^{ij\Theta}\begin{bmatrix} \cos(2j\varphi) & -\sin(2j\varphi) \\ \sin(2j\varphi) & \cos(2j\varphi) \end{bmatrix}$. The circulation operator $K^j$ describes the field after the complete dummy-MZI transformation, whereas the equivalent logical readout plane corresponds to the intermediate plane of the terminal dummy MZI. Since these two reference planes are separated by a single BS transformation, the effective logical readout operator is $W = BS^\dagger$. In the folded configuration (Fig. 1c), the physical output fields are extracted through transmission at the respective BSs. Thus, $W_{ext} = tBS^\dagger$. Since $BS^\dagger\sigma_zBS = -\sigma_y$, the readout transformation has the real rotational form of $BS^\dagger K^jBS$. In the Bloch-sphere representation, the normalized intracavity evolution corresponds to a rotation about the z-axis by $-4j\varphi$. The logical readout operator $W = BS^\dagger$ rotates the intracavity Bloch vector about the x-axis by $\pi/2$, converting the accumulated differential phase into output population oscillations. Thus, the *2j*th-order CBW amplitudes at the equivalent logical readout plane, prior to physical output coupling, are given by:

$$\mathbf{E}^{(2j)} = \begin{bmatrix} E_A^{(2j)} \\ E_A^{(2j)} \end{bmatrix} = BS^\dagger K^j BSE_0 \boldsymbol{e}_u = E_0 r^j e^{ij\Theta} \begin{bmatrix} \cos(2j\varphi) \\ \sin(2j\varphi) \end{bmatrix}. \tag{5}$$

Equation (5) separates the harmonic phase dependence of an individual CBW from its order-dependent common phase and amplitude attenuation. The extraction-plane projection forms the sum and difference of the two circulation eigenmode responses; its channels are distinct from the circulating eigenmodes themselves.

Because $|z_\pm| = r < 1$, the coherent circulation series converges:

$$S = \sum_{j=1}^{\infty} K^j = K(I-K)^{-1} = \begin{bmatrix} \frac{z_+}{1-z_+} & 0 \\ 0 & \frac{z_-}{1-z_-} \end{bmatrix}. \tag{6}$$

Collecting successive even-order fields at the same effective readout plane gives $\mathbf{E} = BS^\dagger S\mathbf{E}_0$ , with complementary amplitudes:

$$E_A = \sum_{j=1}^{\infty} E_A^{(2j)} = E_0 \sum_{j=1}^{\infty} r^j e^{ij\Theta} \cos(2j\varphi), \tag{7a}$$

$$E_B = \sum_{j=1}^{\infty} E_B^{(2j)} = E_0 \sum_{j=1}^{\infty} r^j e^{ij\Theta} \sin(2j\varphi). \tag{7b}$$

Using the eigenvalues $z_\pm = re^{i(\Theta \pm 2\varphi)}$ of the circulation operator $K$ defined in Eq. (4), and the geometric series $\sum_{j=1}^{\infty} z_\pm^j = \frac{z_\pm}{1-z_\pm}$, $|z_\pm| < 1$, the closed-form solutions of Eqs. (7a) and (7b) are obtained as follows:

$$E_A = \frac{E_0}{2}[F_+ + F_-], \tag{8a}$$

$$E_B = -\frac{iE_0}{2}[F_+ - F_-], \tag{8b}$$

where $F_\pm = \frac{z_\pm}{1-z_\pm}$ represent the coherent accumulation factors of the two circulation eigenmodes over successive even-order CBWs. For balanced excitation and readout, $E_B = 0$ is obtained whenever the eigenvalues coincide at $\varphi = \frac{m\pi}{2}(m \in \mathbb{Z})$, independent of $\Theta$. Their common phase nevertheless governs the linewidth and the magnitude of the resonant field buildup. As shown in Eq. (8b), thus, the dark resonance at channel B originates from destructive interference between the two accumulated eigenmode fields.

### ***Eigenphase matching and dark spectral resonances***

We consider the eigenphase-matched regime $\Theta = 2\varphi$, for which $z_+ = re^{i(4\varphi)}$ and $z_- = r$. The second eigenmode provides a resonant coherent reference while the first acquires the phase $4\varphi$. The zero in channel B is consequently the destructive interference between two accumulated complex amplitudes, not a zero of either individual circulation field. Under this condition, Eqs. (8a,b) reduce to $E_A = \frac{E_0 r}{2} \frac{[1+(1-2r)e^{i4\varphi}]}{(1-r)(1-re^{i4\varphi})}$ and $E_B = -\frac{iE_0 r}{2} \frac{(e^{i4\varphi}-1)}{(1-r)(1-re^{i4\varphi})}$. In the configuration shown in Fig. 1c, a single-arm phase scan of the active MZI satisfies $d\chi = d\varphi$. For a constant additional circulation phase $\Delta$, the common circulation phase therefore satisfies $\Theta = 2\varphi + \Theta_0$, where $\Theta_0$ is a constant. Once the initial phase-matching condition $\Theta_0 = 2m\pi$ is established, the relation $\Theta = 2\varphi$ (mod $2\pi$) is maintained throughout the phase scan.

Using $I_j = |E_j|^2$, the intensities of the summed internal fields from the CBW resonator are:

$$I_A = \frac{I_0 r^2}{(1-r)^2} \frac{[(1-r)^2+(2r-1)sin^2(2\varphi)]}{[(1-r)^2+4rsin^2(2\varphi)]}, \tag{8c}$$

$$I_B = \frac{I_0 r^2}{(1-r)^2} \frac{sin^2(2\varphi)}{[(1-r)^2+4rsin^2(2\varphi)]}. \tag{8d}$$

From Eqs. (8c) and (8d), the normalized intensities are:

$$T_A = \frac{(1-r)^2+(2r-1)sin^2(2\varphi)}{(1-r)^2+4rsin^2(2\varphi)}, \tag{9a}$$

$$T_B = \frac{(1+r)^2 sin^2(2\varphi)}{(1-r)^2+4rsin^2(2\varphi)}. \tag{9b}$$

The A channel has a nonzero minimum $r^2/(1+r)^2$, approaching $1/4$ as $r$ approaches unity. In contrast, the B channel exhibits exact extinction ($I_B = 0$) at $\varphi_{min} = \mathrm{m}\pi/2$ and reaches unity at the midpoint, $\varphi_{max} = (2\mathrm{m}+1)\pi/4$, $\mathrm{m} \in \mathbb{Z}$. For the terminated configuration, if the detected field exits through one transmission of the output coupler, the extracted B-port field is $E_{out2} = t\sum_{j=1}^{\infty} E_B^{(2j)} = tE_B$, yielding $I_{out2} = |t|^2 I_B$.

The sum represents interference between indistinguishable circulation histories, in addition to the path interference within each CBW. The same linear transfer function applies to classical fields and narrowband single photons when the contributing histories overlap in the detected mode.

### *FP reference and linewidth comparison*

For comparison, the absolute intensity reflectance of a symmetric lossless FP etalon, with amplitude reflection coefficient $r$ at both mirrors and round-trip phase $2\varphi$, is [29,30]:

$$R_{FP} = \frac{4r^2 sin^2\varphi}{(1-r^2)^2+4r^2 sin^2\varphi}. \tag{10}$$

There are two partial reflections per circulation, so the geometric amplitude factor is $r^2$. The FP maximum reflection is $4r^2/(1+r^2)^2$. The CBW B-channel and FP reflection profiles have phase free-spectral ranges (FSRs) of $\pi/2$ and $\pi$, respectively, resulting in doubled comb teeth in the CBW resonator. Defining the linewidth as the full width at half depth of the dark resonances, equivalently the full width at half maximum (FWHM) of its complementary bright profile, we set $T_B(\varphi_h) = 1/2$ and $R_{FP}(\varphi_h) = R_{FP,max}/2$ relative to resonance at zero. The exact linewidths for high reflectivity are:

$$\Gamma_{FP} \cong 2(1-r), \tag{11a}$$

$$\Gamma_{CBW} \cong \frac{(1-r)}{2}. \tag{11b}$$

Thus, the phase-resolution gain $G_\varphi$ of the CBW resonator is:

$$G_\varphi = \frac{\Gamma_{FP}}{\Gamma_{CBW}} \xrightarrow{\mathrm{r}\to 1} 4. \tag{12}$$

This gain arises from two factors: the single reflection per CBW circulation rather than two in FP, and the doubled phase dependence in even-ordered CBWs. The conventional finesse is FSR/$\Gamma$, giving a finesse ratio $G_\varphi/2$ approaching two: $\frac{\mathcal{F}_{CBW}}{\mathcal{F}_{FP}} = \frac{FSR_{CBW}}{FSR_{FP}} G_\varphi \xrightarrow{\mathrm{r}\to 1} 2$. For identical frequency-to-phase conversion rates ($\mathrm{d}\varphi/\mathrm{d}\nu$), the frequency linewidth ratio equals the phase linewidth ratio, and the spectral-marker density of the CBW resonator is twice that of the FP etalon. When the phase-matching condition is maintained, the local frequency linewidth is $\Gamma_\nu = \Gamma_\varphi/|d\varphi/d\nu|$. Consequently, at identical frequency-to-phase conversion rates, the frequency linewidth is reduced fourfold and the density of extinction markers is doubled. These are architecture-specific comparisons at matched mirror amplitude reflectivities and phase conversion rates, rather than bounds at matched total storage times or optical phase-interaction resources.

### *Numerical calculations*

The numerical calculations of the CBW resonator in Fig. 2 validate the analytical solutions derived above. For this purpose, the general CBW solutions obtained in Ref. [14] are used to evaluate the coherent superposition in Eq. (7b). The infinite series is truncated at a sufficiently large CBW order $N$, exceeding ten times the characteristic reflection number associated with the intensity decay of the corresponding FP etalon. Although the numerical results in Fig. 2 are presented in the phase domain, the corresponding frequency-domain response can be obtained through the phase-to-frequency relation $\varphi = 2\pi\nu\tau$, where $\nu$ is the optical frequency and $\tau$ is the differential propagation delay associated with $\varphi$. In a conventional FP etalon under stationary broadband illumination, the intrinsic spectral linewidth of individual comb teeth is governed by the cavity decay time rather than the coherence time of the incident light, whereas the incident spectral bandwidth determines the available frequency-comb coverage [30]. The same principle applies to the CBW resonator, where successive even-order CBW field amplitudes coherently superpose at each optical frequency without requiring mutual phase coherence among distinct frequency components. Unlike the scalar phase accumulation in an FP etalon, the underlying interference mechanism of the CBW resonator involves cascaded SU(2) transformations in the path basis. Broadband illumination is therefore compatible with CBW-based dark frequency-comb generation, provided that the required phase-matching condition is maintained over the spectral range of interest. The numerical results in Fig. 2 approximate the infinite-order limit by summing successive even-order CBWs up to a sufficiently large order N.

To verify the robustness of the relative resolution enhancement in the high-reflectivity regime, we consider two different values of $r$ in Fig. 2. As a reference, a conventional FP etalon with the same amplitude reflection coefficient is used to determine the reflection number $N_{1\%}$ associated with cavity intensity decay to approximately $10^{-2}$. For $r = 0.90$ ($r = 0.99$), the reflection number required for an intensity decay to approximately $10^{-2}$ is 20 (200). For the CBW resonator, N=200 (N=2000) for $r = 0.90$ ($r = 0.99$) corresponds to an intensity attenuation factor of approximately $10^{-9}$. To approximate the infinite-order limit, N=500 is used for $r = 0.90$ in the upper row, corresponding to a residual intensity factor of $\sim 10^{-23}$, whereas N=3000 is used for $r = 0.99$ in the lower row, corresponding to a relatively higher residual intensity of $10^{-13}$. In both cases, the numerical results confirm the analytical solutions for the CBW DOFR with its predicted resolution enhancement in Eq. (12), as shown in the first and second columns of Fig. 2, respectively. The finite truncation of the coherent superposition results in slight deviations from the analytical intensity profile, accompanied by residual oscillations, as illustrated in the inset of Fig. 2g. Increasing the truncation order to N=5000, corresponding to a residual attenuation factor of approximately $10^{-22}$, eliminates these residual oscillations in the infinite-order limit (not shown). Similar convergence is demonstrated for $r = 0.90$ and N=500 in Fig. 2c. In contrast to the incomplete intensity modulation depth of the FP etalon shown in the red curves in the rightmost column, the CBW resonator exhibits complete intensity modulation between zero and unity for any finite mirror reflectivity after normalization to the analytical maximum, as shown in the second and third columns. As in an FP etalon, the geometrical dimensions of the CBW resonator are not fundamentally restricted by the coherence length of the incident broadband light, provided that the output spectrum is resolved with sufficient spectral resolution.

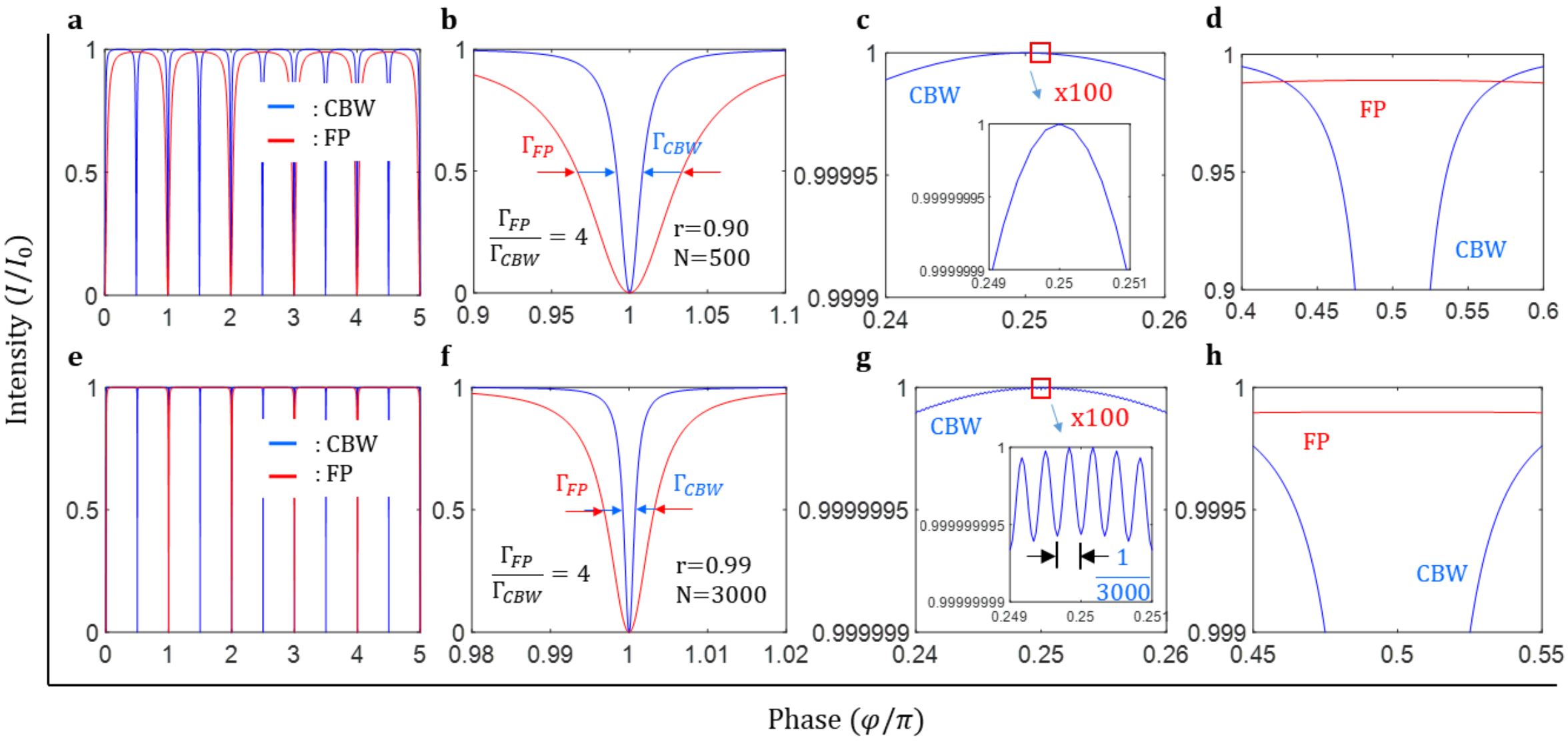

**Fig. 2. Numerical calculations of the dark-comb spectra of the CBW resonator (blue; $I_B$) and FP etalon (red).** **a-d** $r = 0.90$, $\mathrm{N} = 500$ (residual intensity factor: $\sim 10^{-23}$). **e-h** $r = 0.99$, $\mathrm{N} = 3000$ (residual intensity factor: $\sim 10^{-13}$). **a,e** Broad phase scan. **b,f** Enlarged dark resonances. **c,g** CBW intensity maxima, with the inset showing enlarged intensity profiles. The phase period of the residual intensity oscillation is approximately $1/\mathrm{N}$. **d,h** FP intensity maxima less than unity. All intensities are expressed relative to the incident optical intensity.

The numerical calculations in Fig. 2 also confirm a twofold increase in the CBW spectral marker density for both values of $r$ under identical frequency-to-phase conversion rates (see the blue curves in the first column). Considering the definition of finesse as the ratio of FSR to the resonance linewidth, $\mathcal{F} = \mathrm{FSR}/\Gamma_j$ ($j = \mathrm{CBW}, \mathrm{FP}$), the approximately fourfold linewidth reduction and twofold FSR reduction result in an approximately twofold enhancement in the finesse. These spectral advantages make the proposed CBW resonator a promising alternative to conventional FP etalons for high-resolution spectroscopy and radial velocity measurements. In particular, broadband illumination of the CBW resonator enables the generation of high-resolution DOFR. For long-term stability in astronomy applications, active frequency stabilization may be implemented by locking a dark comb tooth of the CBW resonator to an absolute atomic absorption reference [32].

### ***Fisher information of CBW resonator***

Although the spectral resolution enhancement derived in Eq. (12) provides a physical basis for improved frequency discrimination, the ultimate frequency estimation precision depends on both the spectral intensity gradient and the associated detection noise. To quantitatively evaluate the metrological performance of the CBW resonator, we investigate the classical FI and the corresponding CRLB under shot-noise-limited photodetection. Considering the DOFR application of the CBW resonator, optical frequency $\nu$, rather than phase $\varphi$, is adopted as the estimation parameter, with the two domains connected through the frequency-to-phase conversion rate $d\varphi/d\nu$. For a Poissonian incident photon distribution, the mean detected photon number at an optical frequency $\nu$ is expressed as $\mu_j(\nu) = N_0\mathcal{T}_j(\nu) + N_{bg}$, where $N_0$ is the mean incident photon number, $N_{bg}$ is the mean background photon number, and $\mathcal{T}_j(\nu)$ represents the absolute intensity transfer function of either the CBW resonator or the FP etalon ($j = \mathrm{CBW, FP}$). The corresponding FI for frequency estimation is [31]:

$$\mathcal{I}_j(\nu) = \frac{1}{\mu_j(\nu)}\left[\frac{\partial \mu_j(\nu)}{\partial \nu}\right]^2 = \frac{N_0^2\left[\partial_\nu \mathcal{T}_j(\nu)\right]^2}{N_0\mathcal{T}_j(\nu)+N_{bg}}. \tag{13}$$

In the high-finesse regime, the spectral profiles of both resonators in the vicinity of an extinction resonance can be approximated by complementary Lorentzian functions:

$$\mathcal{T}_j(\delta\nu) = D_j\frac{4\delta\nu^2}{\Gamma_j^2+4\delta\nu^2}, \tag{14}$$

$\delta\nu = \nu - \nu_m$ is the frequency detuning from the extinction resonance at $\nu_m$, $\Gamma_j$ is the P of the extinction resonance, and $D_j$ is the absolute intensity modulation depth relative to the incident optical intensity. For negligible background noise, substitution of Eq. (14) into Eq. (13) yields:

$$\mathcal{I}_j(\delta\nu) = \frac{16N_0D_j}{\Gamma_j^2}\left(1 + \frac{4\delta\nu^2}{\Gamma_j^2}\right)^{-3}. \tag{15}$$

In the limit approaching the exact extinction resonance, the FI becomes:

$$\mathcal{I}_j^{(0)} \equiv \lim_{\delta\nu\to 0}\mathcal{I}_j(\delta\nu) = \frac{16N_0D_j}{\Gamma_j^2}. \tag{16}$$

Equation (16) indicates that the FI is inversely proportional to the square of the spectral linewidth and directly proportional to the absolute intensity modulation depth. Thus, the FI enhancement of the CBW resonator relative to the FP etalon under identical incident photon numbers is expressed as:

$$G_{FI} = \frac{\mathcal{I}_{CBW}^{(0)}}{\mathcal{I}_{FP}^{(0)}} = \frac{D_{CBW}}{D_{FP}}\left(\frac{\Gamma_{FP}}{\Gamma_{CBW}}\right)^2. \tag{17}$$

According to Eq. (12), the linewidth ratio approaches four in the high-reflectivity regime under identical mirror reflectivity and frequency-to-phase conversion conditions. Consequently, Eq. (17) yields:

$$G_{FI} \cong 16\frac{D_{CBW}}{D_{FP}}. \tag{18}$$

For identical absolute modulation depth, the CBW resonator thus provides an approximately sixteenfold enhancement in the limiting FI. This enhancement originates from two independent contributions: the doubled phase dependence of the CBW circulation and the half-reduced reflection attenuation per circulation. Each contribution provides an approximately fourfold enhancement in the FI in the high-reflectivity regime.

The CRLB for the standard deviation of a locally unbiased frequency estimator is given by $\sigma_{\nu,j} \geq \frac{1}{\sqrt{\mathcal{I}_j(\nu)}}$. In the ideal limit approaching an extinction resonance, the corresponding frequency estimation bound becomes:

$$\sigma_{\nu,j}^{CRLB} = \frac{\Gamma_j}{4\sqrt{N_0D_j}}. \tag{19}$$

The enhancement in frequency estimation precision is therefore expressed as:

$$G_{CRLB} = \frac{\sigma_{\nu,FP}^{CRLB}}{\sigma_{\nu,CBW}^{CRLB}} = \frac{\Gamma_{FP}}{\Gamma_{CBW}}\sqrt{\frac{D_{CBW}}{D_{FP}}} \cong 4\sqrt{\frac{D_{CBW}}{D_{FP}}}. \tag{20}$$

For identical absolute modulation depth, the CBW resonator provides an approximately fourfold improvement in the ideal frequency estimation bound compared with the FP etalon. This improvement represents an enhancement in the frequency information encoded per incident photon rather than a modification of the standard quantum limit scaling with photon number. It should be noted that Eqs. (16)-(20) describe the ideal limiting behavior near, rather than precisely at, an extinction resonance. In practical measurements, finite background noise and the sign ambiguity of frequency detuning at a symmetric extinction resonance necessitate frequency-resolved measurements on both sides of the resonance or an appropriate modulation-based detection scheme.

Table 1 summarizes the advantages of the CBW resonator for DOFR applications based on the preceding analysis. The enhancement in FI originates from the increased frequency information encoded per incident photon rather than from a modification of the shot-noise scaling with photon number. Consequently, the reduced CRLB does not imply beating the shot-noise limit. Instead, the enhanced sensitivity arises from the architecture-induced spectral resolution enhancement. Even in the single-photon regime, the CBW resonator offers a theoretical fourfold improvement in frequency estimation precision compared with a conventional FP etalon under identical absolute intensity modulation depths and negligible background noise. Although the spectral resolution is independent of the incident photon number, the shot-noise-limited estimation precision improves with the square root of the photon number. Unlike N00N- or GHZ-based quantum sensing, whose practical scalability is constrained by the preparation and preservation of high-order entangled states, the CBW resonator imposes no such requirement on the incident photon number. This architectural advantage makes the CBW resonator a promising platform for scalable precision sensing and optical metrology.

**Table 1. Comparison of the spectral and metrological characteristics of the CBW resonator with conventional FP etalon in a high-reflectivity limit.**

| Parameter | FP | CBW |
| --- | --- | --- |
| FSR | 1 | 1/2 |
| Linewidth ($\Delta\nu_{FWHM}$) | 1 | 1/4 |
| Finesse ($\mathcal{F}$) | 1 | 2 |
| Spectral resolution | 1 | 4 |
| Spectral-marker density | 1 | 2 |
| CRLB on standard deviation | 1 | 1/4 |
| Fisher Information | 1 | 16 |

## Discussion

An important consequence of the CBW resonator is the possibility of generating DOFRs under broadband illumination with enhanced spectral resolution and marker density relative to conventional FP etalons. Unlike conventional mode-locked laser frequency combs [33], the CBW dark frequency comb requires neither periodic optical pulses [33] nor mutual phase locking among distinct optical frequency components [34]. Although artificial absorption lines can also be generated using FP etalons operating in reflection [23], the CBW resonator offers distinct advantages in spectral resolution, marker density, and sensitivity, as summarized in Table 1, while preserving the surrounding spectral continuum. Such spectral characteristics may be particularly beneficial for astronomical radial velocity measurements and broadband precision spectroscopy, where spectral-marker identification and efficient utilization of available optical power are essential.

From a quantum-optical perspective, the CBW resonator provides a platform for investigating the coherent superposition of successive path-basis transformations at the single-photon level. Unlike multiphoton-entanglement-based approaches to spectral superresolution, the underlying mechanism relies on first-order intensity correlation and is therefore applicable to both classical optical fields and single-photon states. This feature may open new opportunities for photon-starved spectroscopy, single-photon spectral characterization, and frequency-bin-encoded quantum information processing [25-28].

Beyond the present DOFR application, the incorporation of cascaded SU(2) transformations into a recirculating optical system suggests a broader class of interferometrically engineered resonators. Independent control of the common and differential phases may provide additional degrees of freedom for tailoring spectral responses, including tunable extinction resonances and reconfigurable optical frequency filters. Further investigations into alternative feedback configurations, broadband phase matching, optical losses, and dispersion may extend the CBW resonator concept beyond conventional frequency-reference applications. Experimental verification of these properties, together with absolute optical throughput and long-term frequency stability [22], remains an important next step.

From a broader physical perspective, the eigenmode interference underlying the CBW resonator is related to ring-resonator-assisted MZI (RAMZI) [35] and electromagnetically induced transparency (EIT) [36]. In RAMZI, the frequency-dependent complex field amplitudes of resonator-loaded interferometric paths are coherently combined to engineer the spectral transfer function. Although the ideal input-output response of the CBW resonator is mathematically analogous to that of an interferometric all-pass filter in RAMZI, its circulation eigenphases originate from successive CBW transformations through alternating phase controls and path-basis exchanges within a folded resonator. Under eigenphase matching, one circulation eigenmode serves as a resonant coherent reference, whereas the other exhibits an enhanced phase response. A related interference principle occurs in EIT, where destructive quantum interference between atomic excitation pathways suppresses optical absorption. Unlike EIT, however, the CBW resonator requires neither resonant light-matter interactions nor material coherence, relying instead on coherent interference between circulating optical fields. These connections place the CBW resonator within the broader framework of interference-engineered spectral resonances while distinguishing its architectural mechanism for generating periodic extinction markers.

## Conclusion

This work proposed a passive coherence de Broglie wave (CBW) resonator architecture that circumvents the spatial scalability limitations of open-loop interferometric cascades by folding successive CBW transformations into a dual-path recirculating cavity. Using a two-mode transfer-matrix framework, we analytically demonstrated that the coherent superposition of successive even orders of CBWs generates a dark optical frequency ruler (DOFR) characterized by exact extinction, complete intensity modulation, and the absence of subsidiary oscillations between adjacent comb teeth. Under identical mirror reflectivity and frequency-to-phase conversion conditions, the coherent superposition of gradually attenuated CBWs collectively yielded an approximately fourfold enhancement in spectral resolution, a twofold increase in spectral-marker density, and a twofold enhancement in finesse compared with an FP etalon in the high-reflectivity regime. The Fisher information analysis further demonstrated an approximately sixteenfold enhancement in the limiting Fisher information and a corresponding fourfold improvement in the ideal frequency estimation bound under shot-noise-limited detection with identical incident photon numbers and absolute intensity modulation depths. Unlike mode-locked laser frequency combs, the CBW DOFR can, in principle, be generated directly under broadband illumination without requiring periodic optical pulses or mutual phase locking among distinct frequency components, provided that the required phase-matching condition is maintained. Furthermore, the same spectral transfer function can be applied to single-photon frequency metrology without requiring multiphoton entanglement. These combined characteristics establish a theoretical foundation for CBW-based DOFR with potential applications in astronomical frequency calibration, broadband precision spectroscopy, and single-photon spectral metrology.

## Acknowledgements

The author gratefully acknowledges Prof. Ben Lee at the Department of Electrical and Computer Engineering, Oregon State University, for hosting the author during the sabbatical leave and for kindly providing office space in the department.

## Data availability

The data supporting the findings of this study are available within the Article. Additional numerical data are available from the corresponding author upon reasonable request.

## Code availability

The numerical code used to generate the results presented in this study is available from the corresponding author upon reasonable request.

## Funding

This work was supported by the IITP-ITRC grant (IITP 2026-RS-2021-II211810) funded by the Korean government (Ministry of Science and ICT), and the GIST Research Project grant funded by the GIST 2026.

## Author contributions

B.S.H. conceived the idea, developed the theoretical framework, performed the analytical and numerical calculations, and wrote the manuscript.

## Competing interests

The author is the founder of Qu-Lidar.

## ORCID

Byoung S. Ham 0000-0003-3609-850